\documentclass[usenatbib]{mnras}

\usepackage{graphicx}	
\usepackage{amsmath,amssymb,amsfonts,mathrsfs} 
\usepackage{bm}		
\usepackage{soul}
\usepackage[flushleft]{threeparttable}
\usepackage{multirow}
\usepackage{xspace}
\usepackage{Custom_Functions}
\usepackage[normalem]{ulem}

\defcitealias{puchwein2015}{P15}		
\defcitealias{puchwein2019}{P19}		
\defcitealias{haardt2012}{HM12}		
\defcitealias{khaire2015a}{KS15}		
\defcitealias{khaire2019a}{KS19}		
\defcitealias{onorbe2017}{OH17}		
\defcitealias{faucher2020}{FG20}		
\defcitealias{gaikwad2018}{G18}	
\defcitealias{gaikwad2023}{G23}	
\defcitealias{becker2021}{B21}	
\defcitealias{zhu2023}{Z23}	

\usepackage[usenames, dvipsnames]{color}
\definecolor{mycolor}{RGB}{0,128,0}
\definecolor{newaddcolor}{RGB}{255,0,255}

\usepackage[normalem]{ulem}

\usepackage{xr}
\title[Mean free path \measurements at $5 < z < 6$]%
{Reconciling mean free path measurements from Ly-continuum profile and Ly$\alpha$ forest at the end of reionization \vspace{-6mm}}

\author[Gaikwad et.al]{Prakash Gaikwad$^{1}$
\thanks{E-mail: \href{gaikwad@iiti.ac.in}{gaikwad@iiti.ac.in}}, Martin G. Haehnelt$^{2}$,
James S. Bolton$^{3}$,
Yongda Zhu$^{4}$,\newauthor
George D. Becker$^{5}$,
Sindhu Satyavolu$^{6}$
Girish Kulkarni$^{7}$,
and Shikhar Asthana$^{8}$
\vspace{2mm} \\
$^{1}$Department of Astronomy, Astrophysics and Space Engineering, Indian Institute of Technology Indore, Simrol, MP 453552, India\\
$^{2}$Kavli Institute for Cosmology and Institute of Astronomy, Madingley Road, Cambridge, CB3 0HA, UK \\
$^{3}$School of Physics and Astronomy, University of Nottingham, University Park, Nottingham, NG7 2RD, UK \\
$^{4}$Steward Observatory, University of Arizona, 933 N. Cherry Ave, Tucson, AZ 85721, USA \\
$^{5}$Department of Physics and Astronomy, University of California, Riverside, CA, 92521, USA \\
$^{6}$Institut de Física d’Altes Energies (IFAE), The Barcelona Institute of Science and Technology, Edifici Cn, Campus UAB, 08193, \\~~Bellaterra (Barcelona), Spain \\
$^{7}$Tata Institute of Fundamental Research, Homi Bhabha Road, Mumbai 400005, India \\
$^{8}$Cancer Research UK Scotland Institute, Switchback Rd, Bearsden, Glasgow G61 1BD \\
}

\date{}

\pubyear{2019}

\begin{document}
\label{firstpage}
\pagerange{\pageref{firstpage}--\pageref{lastpage}}
\maketitle


\begin{abstract}
Measurements of the mean free path (MFP) of H~{\sc i} ionizing photons based on
stacked Lyman continuum (LyC) transmission profiles have previously indicated a decline by a factor of $\sim 11$ between $z=5.08$ and $z=5.93$, implying
a late and patchy end of reionization. This evolution is in mild tension with
MFP measurements from the Ly$\alpha$ forest and with predictions from radiative
transfer simulations. We show that this tension can be
resolved by modeling the LyC and correlated foreground Lyman-series absorption within a patchy reionization framework that includes radiative transfer calculations of the QSO proximity effect. Incorporating these effects  yields MFP
values (in pMpc) of $10.06^{+1.69}_{-1.56}, \: 6.48^{+1.92}_{-1.67}, \:
4.56^{+1.73}_{-1.26}, \:1.90^{+1.56}_{-1.34}$ at $z=5.08, \: 5.31, \:5.65,
\:5.93$ respectively, in excellent agreement with Ly$\alpha$ forest
constraints, thereby reconciling observations and simulations.  We find a smaller impact from quasar radiation than previous works, which translates to larger preferred MFP values at $z>5.31$. At the same time correlated line of sight scatter introduced by patchy reionization leads to a  larger uncertainty in the estimated MFP. Our results highlight the importance of accurately modeling opacity fluctuations and the influence of quasar ionizing radiation in quasar absorption analyses.  The revised MFP evolution also alleviates tensions
with JWST's detection of abundant high-redshift galaxies, supporting an early
onset of reionization without invoking excessive IGM clumping and provides a
coherent picture of the ionizing background and small scale structure in the IGM near the end of reionization.
\end{abstract}


\section{Introduction}
\label{sec:introduction}
The epoch of reionization marks a key transition in the history of the
Universe, during which the intergalactic medium (IGM) transitioned from neutral
to ionized. Quasar absorption spectroscopy provides critical insights into the
late stages of this process. Observations reveal significant scatter in the
effective optical depth distribution \citep{becker2018,bosman2022} and a slightly elevated IGM temperature \citep{gaikwad2020} than expected at $z \sim 6$ if reionization was earlier e.g., \citet{haardt2012}, \citep[also see][]{walther2019,puchwein2019,basu2026}. These
findings suggest that reionization completed relatively late, at a redshift of
$z \sim 5.3$, and proceeded in a highly inhomogeneous manner within the
redshift range $5 < z < 6$. The mean free path (hereafter MFP) of ionizing
photons is expected to evolve during this epoch.  Consequently, measurements of
the \mfp at these redshifts provide an independent and stringent probe of the
timing and morphology of the reionization process.

The \mfp of ionizing photons in the IGM has been measured through the stacking
of quasar absorption spectra blueward of the rest-frame Lyman limit wavelength
at $912 \, \text{\AA}$, employing the composite Lyman Continuum (LyC) profile
fitting method \citep{prochaska2009,worseck2014,gao2025}. This technique works
well at redshifts $z < 5$, where the \mfp significantly exceeds the size of the
proximity zone of background quasars.  Recent studies extended this methodology
to $z > 5$, reporting a substantial decrease in the MFP by a factor of $\sim
11$ from $z = 5.08$ to $z = 5.93$ \citep[albeit with factor of $\sim$2.6 combined  and systematic uncertainties in the MFP at $z = 5.93$, ][here after \citetalias{becker2021},
\citetalias{zhu2023} respectively]{becker2021,zhu2023}. This rapid evolution
reflects the increase in neutral fraction of the IGM at higher redshifts
\citep[also see][]{sindhu2024}.  In a complementary approach, \citet[][here
after \citetalias{gaikwad2023}]{gaikwad2023} measured the MFP by utilizing the
sensitivity of the scatter in the observed effective optical depth distribution
of neutral hydrogen, $\tau_{\text{eff, HI}}$, to the MFP \citep[also see ][for similar approach]{davies2024}.  Their measurements
at $z = 5.1$ align well with those of \citetalias{becker2021}.  However, at $z
= 5.9$, they reported a less pronounced decline in the MFP, by a factor of
$\sim 6$.

A rapid decline in the mean free path from $z=5.1$ to $z=5.9$ is a natural
consequence of patchy reionization. However, the steep drop reported by
\citetalias{becker2021}, \citetalias{zhu2023} remains difficult to reconcile
with state-of-the-art cosmological radiative transfer simulations of
reionization \citep{kulkarni2019a,garaldi2022,cain2021}. Although the
discrepancy between \mfp measurements derived from composite LyC profile
fitting and the \lya forest method is modest ($\sim 1\sigma$), current
reionization models lack sufficient flexibility to reproduce both the scatter
in \taueffHI and the short \mfp simultaneously \citep{lewis2022,cain2025a}.
This discrepancy,  sometimes referred to as the ``Short Mean Free Path Problem'',
highlights a  tension between observational constraints and theoretical
models of reionization. The tension has prompted speculation that key physical
processes, such as unresolved sub-grid recombinations associated with
small-scale structure in the IGM or the presence of neutral islands, may be missing
from existing simulations.

This paper aims to identify the origin of the discrepancy in \mfp measurements
by forward modeling the composite LyC profile while systematically accounting
for observational and modeling uncertainties. Our analysis employs the same
observational dataset as \citetalias{zhu2023}, but incorporates a more realistic
treatment of foreground contamination, quasar proximity-zone effects, and
additional observational systematics such as finite signal-to-noise ratio. This
framework enables a quantitative assessment of the relative impact of these
factors.
Forward modeling of the composite LyC profile has
been employed previously to test and recover MFP measurements
\citep{joshua2024}. \citet{sindhu2024} also measure the MFP by forward modelling LyC profile and compare with observations, however their work is limited to modeling foreground Ly-series transitions with a uniform UVB model. In this work, we directly compare the models that account for the patchy reionization effect on the foreground Ly-series  with
observed composite LyC profiles and observationally derived MFP values,
providing a novel framework to resolve the observed discrepancies. 

This paper is structured as follows. In \S\ref{sec:observation}, we describe
the properties of the observed quasar sample and the stacked LyC profile
adopted from the literature. The simulations and the methodology used to
forward model the LyC profile are presented in \S\ref{sec:simulation} and
\S\ref{sec:method}, respectively. The main results are discussed in
\S\ref{sec:results}, and our conclusions are summarized in \S\ref{sec:summary}.
Throughout this work, we adopt a flat $\Lambda$CDM cosmology consistent with
\citet{planck2014}, with parameters $\Omega_{\Lambda} = 0.692$, $\Omega_{\rm m}
= 0.308$, $\Omega_{\rm b} = 0.0482$, $h = 0.678$, $Y = 0.24$, $n_{\rm s} =
0.961$, and $\sigma_{8} = 0.829$. All distances are expressed in comoving
Mpc$/h$ unless stated otherwise.

\section{Observations}
\label{sec:observation}
Our analysis is based on the stacked composite LyC profiles presented in
\citetalias{zhu2023}. Their dataset comprises 97 quasars observed over a
specified redshift range using GMOS on Gemini, LRIS and ESI on Keck, and
X-shooter on the VLT. The quasars were selected to be sufficiently bright to
ensure reliable detection and to achieve high signal-to-noise ratios (SNR).
The spectral reduction was performed using the custom pipeline described in
\citetalias{becker2021}. In this study, we employ the stacked LyC composite
spectra across four redshift intervals, $4.9<z<6.1$.  During stacking, a strict
signal-to-noise ratio criterion of ${\rm SNR}>20$ was imposed to prevent
contamination from low-quality spectra. Because the analysis focuses on the
shape of the LyC profile rather than its absolute normalization, continuum
fitting of individual quasars is unnecessary; instead the flux normalization at
$912 \; {\rm \AA}$ is treated as a free parameter.

\section{Simulations}
\label{sec:simulation}
\InputFigCombine{{Single_Sightline_Modeling}.pdf}{176}{Schematic illustration
    of the method used to generate a single lightcone skewer in this
    work.}{\label{fig:single-sightline-skewer}}

Our baseline simulations are performed using the pGadget-3 code, a modified
version of the publicly available Gadget-2 code with enhanced gas physics
modules from $z=100$ to $z=2$ \citep{springel2005}.  The hydrodynamical
simulations have a box size of $160\, \:{\rm cMpc}/h$ and utilize $2 \times
2048^3$ particles. A uniform, redshift-dependent ultraviolet background, as
prescribed by \citet{haardt2012}, is applied to evolve the simulations. Outputs
are stored at $40 \: \text{Myr}$ intervals from $z = 40$ to $z = 4$. Halo
catalogs are generated on-the-fly using the Friends-of-Friends algorithm. The
details of these simulations and their validation have been presented
extensively in our previous works \citep{bolton2017,kulkarni2019a}.  To assess
the impact of resolution on our foreground modeling, we supplement the baseline
L160N2048 simulation with additional runs, L40N2048 and L80N2048, employing
smaller box sizes of $40 \: \text{cMpc}/h$ and $80 \: \text{cMpc}/h$,
respectively, while maintaining the same particle number.

To model variations in the mean free path (MFP) of ionizing photons, we
post-process the baseline simulation outputs using our ray-tracing code,
\excitecode.  This code implements the fluctuating MFP model described by
\citet{davies2017}, incorporating an efficient octree-based summation to
compute IGM attenuation \citepalias{gaikwad2023}. The primary free parameter in
our modeling of patchy reionization is the MFP of \HI ionizing photons, denoted
$\lambda_{\rm mfp,HI}$. We vary $\log(\lambda_{\rm mfp,HI})$ from $-0.1$ to
$2.5$ in steps of $0.01$, generating 271 models.  For six simulation snapshots
spanning $z=5.0$ to $z = 6.0$, we generate 271 \excitecode models at each
redshift.  We employ the same set of \excitecode models that we previously used
to infer the \mfp from the observed \taueffHI scatter in
\citetalias{gaikwad2023}. This consistency is essential for isolating the
physical and methodological origins of discrepancies between the \mfp inferred
from the \lya forest and that derived from composite LyC profile fitting
technique.  

The composite LyC profile method is susceptible to contamination from
foreground Lyman-series (hereafter LyS) absorption. The impact of patchy
reionization can be significant when estimating this foreground contribution,
particularly at $5 \leq z \leq 6$. To quantify this effect, we employ outputs
from our baseline hydrodynamical simulation that have been post-processed using
the multi-frequency radiative transfer code \aton. The details of this
simulation are presented in \citet[][their fiducial He-40 model]{asthana2024}.
In this framework, the evolution of the ionizing photon emissivity $\dot{n}_{\rm ion}$ is
calibrated such that the mean transmitted flux of the \lya forest closely
reproduces the observed values over $5 < z < 6$. Notably, although the models once
tuned to match the mean transmission they successfully predict the observed
scatter in the effective optical depth, \taueffHI, without further adjustment.
This consistency indicates that the simulations capture the essential spatial
fluctuations in the IGM opacity during the late stages of reionization.

Since, reionization is largely complete by $z \sim 5.2$–$5.3$
\citepalias{gaikwad2023}, so accurate modeling of the
lower redshift IGM is essential, as significant foreground
absorption arises from residual low-order Lyman-series transitions at $2 < z <
4$. The mean transmitted flux of the \lya forest over this redshift range has
been  measured from large samples of quasar spectra
\citep{becker2013}. To reproduce the appropriate level of foreground opacity,
we rescale the \lya optical depths in our base simulations such that the simulated
mean flux matches the observed values.  

We construct an extended synthetic lightcone along each quasar sightline by
stitching together segments from different models in three redshift regimes, as
illustrated in Fig.~\ref{fig:single-sightline-skewer}. We first identify the
simulation snapshot corresponding to a redshift slightly higher than the quasar
emission redshift ($z > z_{\rm em}$). A lightcone skewer starts from randomly
selected halos with masses  $>10^{11} \:{\rm M_{\odot}}$ that are assumed to
host quasars. The lightcone always begins within the \excitecode model snapshot
at $z > z_{\rm em}$, where the mean free path ($\lambda_{\rm mfp}$) is varied.
We extract a minimum skewer length equal to one simulation box size ($L_{\rm
    box}$) to capture the immediate environment of the quasar and its
surrounding IGM from the \excitecode model (see
Fig.~\ref{fig:single-sightline-skewer}).

We then utilize skewers from the \aton radiative transfer simulation in the
redshift range $5<z<z_{\rm em} - \Delta z(L_{\rm box})$, to account for the
effects of patchy reionization.  At lower redshifts ($z<5$), the sightlines
enter a regime in which reionization is effectively complete. For this portion,
we extract skewers covering $2 \leq z \leq 5$ from the base \sherwood
simulation boxes. For low-redshift quasars in our sample where $z_{\rm em} -
\Delta z(L_{\rm box}) < 5$, the sightline entirely traverses the
post-reionization IGM. In these cases, no skewers are drawn from the \aton
simulation; instead, the foreground LyS absorption is estimated directly from
the base \sherwood\ simulations.

As the lightcone traverses different cosmic epochs, we update the snapshot
redshift accordingly, interpolating the physical quantities between snapshots to
obtain the co-evolving fields at any intermediate redshift $z_i$ where
$2<z_i<z_{\rm em}$. Once a skewer exits the simulation box of comoving length
$L_{\rm box}$, the origin and direction of the subsequent skewer are randomly
reoriented to sample independent regions of the large-scale structure. 
In summary, to construct a single continuous sightline, we combine all three
simulation components—the \excitecode models for varying \mfp, the \aton
radiative transfer outputs for high-redshift patchiness, and the rescaled
low-redshift IGM model—into a unified lightcone skewer that self-consistently
accounts for absorption across the full redshift range.


\section{Method}
\label{sec:method}
\InputFigCombine{{Foreground_Method_Illustration}.pdf}{170}{Figure illustrates
    our method for modeling foreground Ly-series absorption. A long lightcone
    skewer is extracted from the simulation snapshots spanning $2<z<z_{\rm
        em}$. Different Ly-series transitions originate from distinct redshift
    ranges.  The series of dotted lines on the top right of the figure shows the ascending Ly-series windows. The \lya forest is shown in the top for illustration, we compute all the Ly-series forest as shown in the bottom sub panels. Low-order transitions
    ($<$Ly-10) lie outside the quasar near zone (dotted red circle) and
    contribute significantly to the total foreground absorption. Because the
    quasar proximity effect selectively affects higher-order transitions, the
    stacked total foreground absorption is correlated with the intrinsic LyC
    signal. As a result the foreground absorption is relatively flat compared
    to previous studies. These changes in the foreground characteristics
    naturally leads to a longer mean free path in our
    analysis.}{\label{fig:foreground-illustration}}

\InputFigCombine{{Ly_Series_Contribution_Comparison}.pdf}{175}{ Comparison of
    foreground Ly-series absorption (Ly$\alpha$ to Ly$-40$) calculated from
    the Patchy simulation with that from Uniform UVB simulations at $z=5.08$ (left) and $z=5.93$
    (right). In the Patchy reionization simulations, Ly-series lines are affected by
    fluctuations in the UVB at $z>5.0$, making this approach physically
    motivated. Low-order transitions that are distant from the quasar at $z<5$,
    remain unaffected. Gray curves show the Ly-series profiles from the patchy
    model along individual sightlines, while the solid blue curve represents
    the average over all sightlines. The red dashed curves from
    \citet{becker2021} are vertically shifted to facilitate shape comparison with uniform UVB model (see text for details). At $z=5.08$, the shape of the Patchy and uniform
    UVB foreground closely matches with the literature
    \citep{becker2021,joshua2024}, whereas at $z=5.93$, the profiles and their
    scatter differ systematically, contributing to our mean free path
    measurements being larger and in agreement with \lya forest constraints.
    \citet{joshua2024} accounted for patchy reionization in their model when
    estimating the foreground absorption consistent with our patchy model foreground.
    Individual sightline profiles (gray curves) are used in our Fluctuating
    model to generate synthetic mock spectra.
}{\label{fig:ly-series-foreground-local-case}}

\InputFigCombine{{Reconcile_MFP_Measurements}.pdf}{176}{Panels A to D show the
    marginalized likelihood, $-2 \: \log \mathscr{L}$ (analogous to $\chi^2$),
    as a function of mean free path from $z=5.08$ to $z=5.93$. The 
    blue solid and
    red dashed curves correspond to the Fluctuating and Averaging models,
    respectively. The best-fit values  correspond to the minima, with $1\sigma$
    uncertainties shown by horizontal lines of the corresponding color. The mean
    free path from the Fluctuating model is consistent with the Ly$\alpha$ forest
    measurements of \citetalias{gaikwad2023} (black vertical line with shaded
    region), while the Averaging model agrees with \citetalias{zhu2023} (green
    vertical line with shaded region]). The Fluctuating model is physically
    more motivated (see text). Panel E shows the redshift evolution of the mean
    free path from the Fluctuating model, which is well reproduced by current
    radiative transfer simulations \citep[along with recent measurements by][]{sindhu2024}
    without requiring excessive sub-grid
    recombinations, resolving the short mean free path
    problem. For clarity, only selected literature data points are shown. A more complete version of panel E, including all literature data points, is provided in Appendix C.}{\label{fig:mfp-evolution}}
In the literature, the composite LyC profile is  modeled following the
formalism introduced by \citet{prochaska2009}. This framework decomposes the
observed profile into three main components: (i) the intrinsic LyC emission
profile, (ii) the foreground LyS absorption, and (iii) the
observational parameterization. Mathematically, the composite LyC profile can
be expressed as,
\begin{equation}
\label{eq:afm-model}
f^{\rm obs}_{\lambda} = f^{\rm SED}_{\lambda} \; \langle e^{-\tau^{\rm LyS}}\rangle_{\rm los} \: \langle e^{-\tau^{\rm LyC}}\rangle_{\rm los} + f_{\rm 0}
\end{equation}
where $f^{\rm SED}_{\lambda}$ denotes the mean intrinsic spectral energy
distribution (SED) of quasars, $f_{0}$ represents a normalization constant that
accounts for zero-point offsets in the observed flux, $\langle e^{-\tau^{\rm
LyS}}\rangle_{\rm los}$ is the mean transmission associated with the
foreground LyS absorption and $\langle e^{-\tau^{\rm LyC}}\rangle_{\rm los}$ is
the mean transmission of the intrinsic LyC signal. The angle brackets
indicate an average over multiple sightlines, similar to the observational
stacking procedure.

While the above formalism is straightforward to implement, it is limited by its
simplified physical representation. In reality, each quasar sightline originates from the quasar and subsequently propagates through the IGM where the emitted ionizing photons experience absorption at different epochs, producing
the foreground LyS absorption. In observations, multiple such sightlines are
typically combined to construct a composite LyC profile. Therefore, each
individual sightline inherently includes contributions from the intrinsic LyC
signal modulated by the finite \mfp of ionizing photons in the IGM, the
ionization due to radiation from quasar (proximity effect), and the cumulative
foreground LyS absorption. These physical effects are all imprinted on the
spectra before they are stacked to produce the composite profile.
Eq.~\ref{eq:afm-model} implicitly assumes that the intrinsic LyC signal and the
foreground LyS absorption can be stacked independently of each other. This
simplification neglects the physical correlation between the two. To capture
this correlation more accurately, we introduce the following modification to the
above formalism:

\begin{equation}
\label{eq:ffm-model}
f^{\rm obs}_{\lambda} = \big\langle f^{\rm SED}_{\lambda} \; e^{-\tau^{\rm LyS}} \: e^{-\tau^{\rm LyC}}  + f_{\rm 0} \big \rangle_{\rm los} \;\; .
\end{equation}
In our modified approach, the stacking is performed after combining the effects
of the intrinsic LyC profile, foreground LyS absorption, and observational
parameterization along each individual sightline. While this method is
computationally more expensive, it is physically more realistic, as it mirrors
the procedure followed in observational analyses. In this work, we refer to the
composite LyC profiles modeled using Eq.~\ref{eq:afm-model} as the
``\textit{Averaging Model}'', while those based on Eq.~\ref{eq:ffm-model} are
termed the ``\textit{Fluctuating Model}''. 

We post-process each sightline with 1D radiative transfer calculations to model
the local impact of the quasar's intense radiation in the proximity region.
Three parameters characterize the quasar proximity effect: the UV spectral
index $\alpha_{\rm UV}$, the ionizing spectral index $\alpha_{\rm ion}$, and
the quasar lifetime $t_{\rm qso}$. The photon emission rate, $\dot{N}$, for
each quasar is determined by converting the observed absolute magnitude,
$M_{1450}$, into the luminosity at $1450 \;{\rm \AA}$, $L_{1450}$. The
luminosity at the \HI ionization edge is then computed as $L_{\rm HI} =
L_{1450} \: (\nu_{912}/\nu_{1450})^{\alpha_{\rm UV}}$, where $\nu_{912}$ and
$\nu_{1450}$ are the frequencies at $912$ and $1450 \; {\rm \AA}$,
respectively. The quasar photon emission rate is obtained by integrating $L_\nu
= L_{\rm HI} \: (\nu/\nu_{912})^{\alpha_{\rm ion}}$ over all \HI ionizing
frequencies. We generate a grid of quasar proximity models with $\alpha_{\rm
    UV} = -0.4, -0.6, -0.8$, $\alpha_{\rm ion} = -1.2, -1.5, -1.8$, and $\log(t_{\rm
    qso}/{\rm Myr})$ ranging from $-1.0$ to $1.3$ in steps of $0.1$
\citep[see][for details]{sindhu2023}, combined with 271 models of mean free
path variation. Our implementation of 1D radiative transfer follows the
methodology described in \citet{bolton2007b,sindhu2023b}. 

We calculate the foreground contribution to the intrinsic LyC profile along each
sightline by identifying the low-redshift interval for each LyS transition that
contributes to the quasar rest-frame wavelength range $850$–$914 \;{\rm \AA}$.
The optical depth for each transition is then computed using the co-evolving
physical fields from the appropriate redshift range mapped onto the observed
rest-frame wavelength grid via interpolation. We account for the Ly-1
(Ly$\alpha$) to Ly-40 transitions in our foreground calculations using
the atomic database from NIST. Along each sightline, the quasar proximity
effect and mean free path variation are incorporated.  Importantly, we account
for the effect of patchy reionization on the foreground estimation. The quasar
near-zone also influences the foreground absorption as the contribution to the
total absorption originates from locations progressively closer to the quasar
emission redshift for higher-order LyS transitions.  This naturally introduces
a correlation between intrinsic LyC signal and foreground absorption for each
sightline, capturing their covariance in the Fluctuating Model.  

In previous studies, the foreground Ly-series absorption was modeled using the
uniform UVB simulations from the \sherwood simulation suite, where the optical
depths were rescaled to reproduce the observed evolution of the mean Ly$\alpha$
forest transmission. However, it is now well established that hydrogen
reionization remains patchy at $z>5$ \citep{kulkarni2019a,gaikwad2023}. During
this epoch, reproducing only the observed mean transmission is insufficient; a
realistic model must also capture the large sightline-to-sightline scatter in
the effective optical depth (\taueffHI). This additional variance modifies
the shape of the foreground Ly-series absorption profile. Consequently, it is
important to estimate the foreground using patchy reionization simulations that
simultaneously reproduce both the observed mean transmission and the
distribution of \taueffHI.

The figure \ref{fig:ly-series-foreground-local-case} illustrates the impact of
patchy reionization and a uniform UVB on the foreground Ly-series absorption.
The foreground is computed along individual sightlines following the procedure
described in Figs. \ref{fig:single-sightline-skewer} and
\ref{fig:foreground-illustration}. In the patchy reionization model, the
lightcone construction naturally follows the spatially fluctuating UVB field at
$z>5$, ensuring that both the mean transmission and the observed scatter in
\taueffHI are incorporated into the foreground calculation. This treatment
produces a foreground absorption profile with a shape that differs from that
used in literature. As shown in Fig. \ref{fig:ly-series-foreground-local-case},
the patchy model is in good agreement with the foreground model of
\citet{becker2021,joshua2024} at $z=5.03$, whereas at $z=5.93$ it predicts
systematically stronger foreground absorption.

To isolate the origin of this difference, we repeat the calculation using the
uniform UVB \sherwood simulation in place of the patchy reionization model. The
resulting average foreground profile closely reproduces that of
\citet{becker2021}. A direct comparison between the patchy and uniform UVB
models in Fig. \ref{fig:ly-series-foreground-local-case} demonstrates that
patchy reionization  combined with RT calculations of the proximity zone modifies the shape of the foreground Ly-series absorption
profile, which in turn systematically biases the mean free path inferred from
stacked LyC analyses.

For clarity, the foreground profile from \citet{becker2021} is vertically
shifted in Fig. \ref{fig:ly-series-foreground-local-case}, as our primary
interest is the shape of the foreground profile rather than its normalization.
The normalization is largely degenerate with the parameter $f_0$ in Eqs.
\ref{eq:afm-model} and \ref{eq:ffm-model} and therefore has little impact on the
inferred mean free path. In contrast, the shape of the foreground absorption
profile directly influences the composite LyC profile and is therefore critical
for accurate \mfp measurements. The small-scale fluctuations present in our
modeled foreground arise naturally from the line-of-sight treatment of the
radiative transfer calculations. By comparison, \citet{becker2021} estimated the
foreground using a geometric dilution model with IGM attenuation derived from
optical depths rescaled in the \sherwood simulations. Using the L40N2048 and
L80N2048 models, we have tested and validated that variations in simulation
resolution do not significantly affect the inferred \mfp due to its degeneracy
with $f_{\rm 0}$.

In our foreground modeling, the transmission is calculated separately for all
foreground LyS transitions. In contrast, previous studies typically estimate the
foreground LyS contribution by first computing the \lya optical depth and then
rescaling it according to the oscillator strengths and wavelength of
higher-order transitions. This approximation can introduce inaccuracies,
particularly in regions with high column density, which are more prevalent in
the patchy reionization regime. By calculating the optical depth for each
transition individually, our approach is computationally more demanding but
ensures better accuracy in modeling foreground absorption. In summary, our
modeling of LyS foreground absorption accounts for its correlation with the
intrinsic LyC signal, the effects of patchy reionization, and limited simulation
resolution. This provides a robust and physically motivated treatment of
foreground absorption in our analysis.

\textit{Finally, we emphasize that the Fluctuating model employs the individual
    foreground Ly-series absorption profiles (gray curves in Fig.
    \ref{fig:ly-series-foreground-local-case}) computed from the patchy
    reionization simulation, whereas the Averaging model uses the foreground
    profile derived from the uniform UVB simulation. This distinction is
    essential for understanding the systematic differences between the two
    approaches to the inferred mean free path.}
%


We then post-process all the  sightlines to account for observational effects
such as instrumental resolution and finite SNR \citepalias{zhu2023}. For a
redshift bin containing $N_{\rm qso}$ quasars, we generate $N_{\rm qso}$
simulated individual LyC profiles and compute a corresponding composite LyC
profile, which constitutes a single mock realization. This procedure is
repeated 100 times for each combination of the five free parameters in our
model to estimate covariance matrices.  Similar to flux power spectrum
analyses, the composite LyC profile is divided into 16 bins in the rest-frame
wavelength range $850$–$914\;{\rm \AA}$, with bin centers at $852, 856, \dots,
912\;{\rm \AA}$ and a bin width of $4 \;{\rm \AA}$. The maximum likelihood
($\mathscr{L} \propto e^{-\chi^2/2}$) is then calculated  using the observed
data, the five parameter model, and the covariance matrix estimated from the 
simulations. To estimate the final uncertainty  in our mean free path
measurements, we marginalize over all other parameters. 



\section{Results}
\label{sec:results}
\InputFigCombine{{Fluctuating_Foreground_Model_Flow_Chart}.pdf}{174.0}{Schematic illustration of the two approaches used to model the composite LyC profile. The Fluctuating model, adopted in this work, provides a more physical treatment by accounting for line of sight scatter and the correlation between the intrinsic LyC signal and Ly-series foreground absorption, yielding mean free path measurements consistent with Ly$\alpha$ forest observations.}{\label{fig:foreground-flow-chart}}
Fig. \ref{fig:mfp-evolution} shows constraints on the \mfp from the Fluctuating
and Averaging models. The best-fit value of $\lambda_{\rm mfp}$ corresponds
to the minimum of the $-2 \log \mathscr{L}$ curve, and the $1\sigma$
uncertainty is indicated by the horizontal dashed lines. We use the $-2 \: \log
\mathscr{L}$ quantity that allows us to clearly visualize deviations from a
parabolic shape.  Panels A–D present the constraints on the mean free path
across four redshift bins, spanning $z=5.08$ to $z=5.93$. For comparison, we
also show the corresponding \mfp measurements from \citetalias{zhu2023} and
\citetalias{gaikwad2023} using shaded region. A comparison of panels A to D
reveals clear redshift evolution of the mean free path, with the best-fit \mfp
shifting systematically toward lower values at higher redshifts. The best-fit
\mfp values from our Fluctuating model show excellent agreement with the mean
free path measurements inferred from the \lya forest by
\citetalias{gaikwad2023} across all redshifts. However, our \mfp estimates are
systematically larger than the corresponding values from \citetalias{zhu2023}
at $z=5.65$ and $5.93$. Our Fluctuating Model yields MFP  values (in pMpc) of
$10.06^{+1.69}_{-1.56}, \: 6.48^{+1.92}_{-1.67}, \: 4.56^{+1.73}_{-1.26},
\:1.90^{+1.56}_{-1.34}$ at $z=5.08, \: 5.31, \:5.65, \:5.93$ respectively.

To investigate the cause of this short mean free path problem, we repeated the
analysis using the Averaging model. We first compute the foreground using a
method identical to that explained in \citetalias{becker2021}. In particular we
use the uniform UVB Sherwood simulation suite with rescaled optical depth to
match the observed mean flux across the foreground redshift range. In the
Averaging model, the intrinsic LyC profiles and the foreground LyC absorption are
stacked separately and combined afterward to form the composite LyC profile. In
the Averaging model, we neglect three key physical effects: (i) the large
sightline-to-sightline scatter in the foreground absorption, (ii) the
correlation between the LyS foreground and the intrinsic LyC signal, and (iii)
the fact that reionization is patchy at $z>5.3$. Neglecting these effects in
our Averaging model yields MFP measurement (in pMpc) of $10.90^{+1.26}_{-1.24},
\: 5.96^{+1.33}_{-1.33}, \: 3.54^{+0.89}_{-0.74}, \:0.81^{+0.26}_{-0.21}$ that
are systematically smaller (except in first redshift bin) than the one inferred from the Fluctuating model.
For the Averaging model, the best-fit \mfp values are in very good agreement with
the \citetalias{zhu2023} measurements at all redshifts. We note that because our simulations use the QUICKLya approach, they do not include self-shielded Lyman Limit Systems \citep[LLS, ][]{miller2019}. Accounting for LLS systems would increase the foreground Lyman-series opacity—especially at $z = 5.0$ and may result in a slightly larger mean free path.

In contrast, the Fluctuating model naturally incorporates these effects, making
the shape of the likelihood  distribution sensitive to the correlation between
the foreground absorption and the intrinsic LyC emission. The noticeable
deviation from a simple Gaussian form in this model at $z=5.93$ indicates
correlations between foreground and intrinsic LyC signal.  We emphasize that
this effect is most prominent in the highest redshift bin, $z=5.93$, where the
intrinsic LyC signal is intrinsically weak owing to the shorter mean free path,
while the LyS foreground absorption becomes increasingly stronger as the IGM
becomes more neutral with redshift. Conversely, at $z=5.08$, the mean free path
is expected to be much larger, resulting in a stronger intrinsic LyC signal,
while the Universe is already highly ionized and the LyS foreground
correspondingly weaker. In this regime, the intrinsic signal dominates over the
foreground absorption, and the correlation between the two becomes less
significant. As a result, our inferred mean free path values at $z=5.08$ show
excellent agreement with both \citetalias{zhu2023} and
\citetalias{gaikwad2023}.

The uncertainties in our \mfp measurements are somewhat smaller even after
marginalizing over the nuisance parameters. When incorporating these effects in
our earlier work, we modeled the quasar proximity region assuming simple
geometric dilution modified by IGM attenuation.  This approach requires
assumptions about the strength of the ionizing background and its scaling
relative to the quasar radiation, characterized by a parameter $\xi$. Since
$\xi$ is not directly constrained by observations, physically motivated choices
allow for large variation in simulations.  Consequently, marginalizing over
$\xi$ increased the modeling uncertainty and broadened the inferred errors 
of the \mfp in previous analyses. In contrast, our work directly forward-models the
quasar proximity region using one-dimensional radiative transfer simulations,
thereby incorporating these effects self-consistently. This approach
significantly reduces modeling uncertainties, making our \mfp error estimates
primarily limited by observational systematics rather than modeling
assumptions.

In panel E of Fig. \ref{fig:mfp-evolution}, we compare our results with the
evolution of the \mfp derived from two radiative transfer simulations, \aton
and {\sc flex-rt}.  The \mfp evolution predicted by our Fluctuating model is in
good agreement with that from \aton, demonstrating that radiative transfer
simulations calibrated to reproduce the observed \lya forest mean flux are also
consistent with the \mfp inferred from composite LyC profile measurements. In
contrast, the {\sc flex-rt} simulation tends to lie near the lower $1\sigma$
boundary of our inferred \mfp values. This difference is consistent with
expectations, since {\sc flex-rt} may be producing a larger scatter in the \lya
effective optical depth compared to observations. At the same time, the \mfp
evolution from the Averaging model appears more consistent with {\sc flex-rt}. It
is also evident that the \aton and {\sc flex-rt} models together span the
observed range of  \mfp values. Thus, not only the best-fit \mfp evolution
but also the associated $1\sigma$ uncertainties can be well reproduced by
existing radiative transfer simulations without invoking any significant
tension with \lya forest observations. We emphasize that achieving such
agreement would be extremely challenging if the mean free path were as short as
that reported by \citetalias{zhu2023}. Overall, our results demonstrate that
the consistency between \mfp measurements from composite LyC profile analyses
and those inferred from \lya forest observations can be achieved naturally
within the framework of existing reionization models, without requiring major
modification to their underlying physical assumptions.

Fig. \ref{fig:foreground-flow-chart} illustrates the main difference
between this work and that in the literature. There are two main important effects
that leads to larger mean free path
measurements than previous work. First we account for the patchy reionization effect
that introduces scatter in foreground opacity while modeling the LyS foreground
calculations. Second the LyS foreground is correlated with the intrinsic LyC signal
as shown in Fig. \ref{fig:foreground-illustration}. In an optically thin IGM,
the correlations between LyS foreground and LyC signal
alone have little impact on the mean transmission. This is because the
line-of-sight scatter in transmission is also relatively small in this regime.
This is consistent with our analysis. For example, at $z = 5.08$, where the IGM
is observed to be fully ionized, the mean free path constraints obtained using
fluctuating model and average model approaches are in good agreement (Azim et.al. in prep). 

However, the effect of patchy reionization is more important at $z = 5.93$ where the morphology of neutral fraction is inhomogeneous. For highest redshift bin, a significant fraction of sightlines
passes through the patchy IGM at $5.3 < z < 6$, resulting in much larger
line-of-sight scatter in the transmission. As shown in Fig.
\ref{fig:foreground-flow-chart}, the foreground absorption from higher-order
LyS transitions, starting from Ly$\gamma$ onward, arises from $z > 5.3$.
This introduces correlations among the different LyS transitions and between the
LyS and LyC transmission. Since the line-of-sight scatter is significant in this
redshift range, these correlations become important and affect the shape of the
total foreground absorption.  

Prior to this work, \citet{joshua2024} model the effect of patchy
reionization on foreground LyS profile. Their work largely focused on recovering
the mean free path from  1000 forward modeled LyC + LyS stacked profile
(similar to our fluctuating model) using \citet{becker2021} method (similar to
our average model).  The comparison of the two models show wavelength dependent
differences in the shape of the profiles (see their fig 8). In their analysis,
these differences are treated as effects that can be absorbed into the overall
normalization. In our analysis, we directly compare the composite transmission
obtained by multiplying the LyC and LyS transmissions along individual
sightlines before stacking with the observed spectrum. We find that changing the
normalization alone does not provide the best match to the observations.
Instead, accounting for the correlations gives a better match to the shape of
the composite transmission. This is because in \citet{joshua2024}, the fiducial
model is derived by stacking 1000 forward modeled LyC + LyS profiles. Whereas in
our analysis we stack exactly $N_{\rm obs}~(<1000)$  number of forward modeled
LyC + LyS profiles. In such a scenario, the scatter  and correlation between sightline is
important  and thus leads to a somewhat larger inferred mean free path at $z =
5.93$.  Therefore, the improvement in our analysis is due to a combination of
these effects including the use of a patchy reionization model, a more realistic
treatment of the proximity effect and the correlations between LyS and LyC
signal, as they can affect the shape of the composite transmission and,
consequently, the inferred mean free path.  We emphsize that this is an
important distinction between our analysis and the previous approaches.

It is noteworthy that the mean free path predicted by simulations depends on
both the mass resolution and the simulation box size. Higher mass resolution can
lead to a lower mean free path, bringing the simulated values closer to the
measurements. For example, the L40N2048 model of \citet{feron2024} reproduces
the mean \lya forest transmission while predicting a lower mean free path. However,
its relatively small box size of 40 cMpc/h may limit its ability to capture the
full range of opacity fluctuations observed in the \lya forest, where dark gaps
can extend over scales larger than 40 cMpc/h \citep{zhu2021}. This highlight the
importance of simultaneously considering both the mean free path from LyC stacking and the full \lya forest opacity
distribution  when evaluating models of the IGM. In this work, we show that a
model that reproduces the observed \lya forest opacity distribution can also
reproduce the observed LyC stacking signal.

Our new \mfp measurements have broad implications for reionization and galaxy
formation. The previously reported steep decline in \mfp with redshift
interpreted as a late and rapid reionization, in tension with JWST's discovery
of abundant high-$z$ galaxies. Our results alleviate this tension, suggesting
that high-$z$ galaxies can drive to early reionization without being conflict
with the \lya forest data.  They also remove the need for excessive small-scale
IGM clumping that enhances recombination to explain short \mfp values
\citep{choudhury2025}. Consequently, our findings ease constraints on the
ionizing photon budget, dark matter models, and small-scale IGM structure
\citep{cain2023a,cain2023b,cain2025a}, offering a more consistent picture of
the physical state of the IGM and the ionizing sources at the end of
reionization.

\section{Summary}
\label{sec:summary}
Measurements of the mean free path (MFP) from stacked Lyman-continuum (LyC)
transmission profiles in quasar absorption spectra show a  decline by a
factor of $\sim11$ (with a factor of $\sim$2.6 combined statistical and systematic uncertainty) between $z=5.08$ and $z=5.93$. This sharp evolution is in
moderate tension ($\sim1.2\sigma$) with MFP estimates from the Ly$\alpha$ forest opacity fluctuations.
Moreover, state-of-the-art radiative transfer simulations struggle to
simultaneously reproduce the observed scatter in Ly$\alpha$ effective optical
depth, $\tau_{\rm eff}^{\rm HI}$, and the extremely low MFP at $z=5.93$. This
discrepancy  is sometimes  referred to as the “short mean free path” problem.

We demonstrate that this tension that for many credible reionization simulations is only rather mild can be resolved by modeling the LyC and Lyman-series absorption using simulations of patchy reionization. Our model accounts for the sightline-to-sightline variations in opacity and uses radiative transfer calculations to estimate the impact of the quasar ionizing radiation on the correlated LyC and LyS absorption.  
We find a smaller impact from quasar radiation than previous works, which translates to larger preferred MFP values (see also discussions in \citetalias{becker2021,zhu2023}). At the same time, line of sight scatter introduced due to patchy reionization leads to a somewhat larger uncertainty in the estimated MFP.  These two effects incorporated in our Fluctuating Model yields MFP values (in pMpc) of $10.06^{+1.69}_{-1.56}$, $6.48^{+1.92}_{-1.67}$,
$4.56^{+1.73}_{-1.26}$, and $1.90^{+1.56}_{-1.34}$ at $z=5.08$, 5.31, 5.65, and
5.93, respectively that are fully consistent with Ly$\alpha$ forest constraints.

The revised MFP evolution helps with mitigating the ionizing photon budget and the need for excessive IGM clumping, offering a coherent view of the ionizing background and small-scale IGM structure near the end of reionization.





\section*{Acknowledgments}
P.G. acknowledges support from  PMECRG-ANRF (ANRF/ECRG/2025/000496/PMS). The
\sherwood simulations and its post-processing were performed using the Curie
supercomputer at the Tre Grand Centre de Calcul (TGCC), and the DiRAC Data
Analytic system at the University of Cambridge, operated by the University of
Cambridge High Performance Computing Service on behalf of the STFC DiRAC HPC
Facility (www.dirac.ac.uk). This equipment was funded by BIS National
E-infrastructure capital grant (ST/K001590/1), STFC capital grants ST/H008861/1
and ST/H00887X/1, and STFC DiRAC Operations grant ST/K00333X/1. DiRAC is part
of the National E- Infrastructure. Support by ERC Advanced Grant 320596 `The
Emergence of Structure During the Epoch of reionization' is gratefully
acknowledged. MGH acknowledge the support of the UK Science and Technology
Facilities Council (STFC) and  the National Science Foundation under Grant No.
NSF PHY-1748958. For the purpose of open access, the author has applied a
Creative Commons Attribution (CC BY) license to any Author Accepted Manuscript
version arising from this submission.

\section*{Data Availability}
The data underlying this article are available in the article and in its online
supplementary material. Any other data underlying this article will be shared on 
reasonable request to the corresponding author.



\bibliographystyle{mnras}
\bibliography{excite_HI} 


\clearpage
\appendix

\section{Intrinsic Lyman Continuum Profile Modeling}
By construction, the \excitecode skewers incorporate variations in the
mean free path near the quasar emission redshift ($z_{\rm em}$). However, the
local impact of the quasar's intense radiation field in the proximity region is
not included in \excitecode. To account for this, we post-process each
sightline with 1D radiative transfer calculations starting from the quasar
location. Three parameters characterize the quasar proximity effect: the UV
spectral index $\alpha_{\rm UV}$, the ionizing spectral index $\alpha_{\rm
ion}$, and the quasar lifetime $t_{\rm qso}$.

The photon emission rate, $\dot{N}$, for each quasar is determined by
converting the observed absolute magnitude, $M_{1450}$, into the luminosity at
$1450 \;{\rm \AA}$, $L_{1450}$. The luminosity at the \HI ionization edge is
then computed as $L_{\rm HI} = L_{1450} \: (\nu_{912}/\nu_{1450})^{-\alpha_{\rm
UV}}$, where $\nu_{912}$ and $\nu_{1450}$ are the frequencies at $912$ and
$1450 \; {\rm \AA}$, respectively. The quasar photon emission rate is obtained by
integrating $L_\nu = L_{\rm HI} \: (\nu/\nu_{912})^{-\alpha_{\rm ion}}$ over all
\HI ionizing frequencies \citep[see][]{sindhu2023b}.

We generate a grid of quasar proximity models with $\alpha_{\rm UV} = -0.4, -0.6,
0.8$, $\alpha_{\rm ion} = -1.2, -1.5, -1.8$, and $\log(t_{\rm qso}/{\rm Myr})$
ranging from $-1.0$ to $1.3$ in steps of $0.1$, combined with 271 models of
mean free path variation (see \S\ref{sec:simulation}). The chosen range of
$t_{\rm qso}= 0.1$ to $20$ Myr, is motivated by current observational
constraints. Our implementation of 1D radiative transfer
follows the methodology described in \citet{bolton2007b,sindhu2023b}.  These
calculations are computationally intensive due to the small time-steps required
to accurately track the propagation of the ionization front. To mitigate this,
we implement the 1D radiative transfer on NVIDIA GPUs for parallelism across
different models.  Nevertheless, even with GPU parallelism, the computations
remain costly, particularly for longer quasar lifetime models.

We assume that the parameters affecting quasar proximity effect remain constant
within a given redshift bin; that is, we do not include sightline-to-sightline
variations, as these parameters are not known a priori for individual quasars.
This simplification does not significantly impact our analysis, since the
influence of quasar parameters on the LyC profile is considerably smaller than
that of the mean free path. Our method of modeling the quasar proximity zone
differs from that of \citet{becker2021,zhu2023}, who employ geometric dilution
combined with IGM attenuation. That approach requires additional free
parameters (e.g., $\xi$) to describe the quasar proximity region, which
introduces larger modeling uncertainties.  Consequently, the uncertainty on
$\lambda_{\rm mfp}$ measurements in our study is expected to be smaller than
those reported in the literature, while the observational uncertainties remain
unchanged across modeling approaches.  Importantly, we perform 1D radiative
transfer calculations for each value of the mean free path along a large number
of sightlines. In summary, the intrinsic LyC profile is obtained by
post-processing the \excitecode skewers with these 1D radiative transfer
simulations.


\section{Parameter sensitivity}
We post-process the sightlines that incorporate the effects of MFP variations,
quasar proximity regions, and foreground Ly-series absorption. to account for
observational effects. After computing the net LyC profile for each sightline,
the simulated spectra are resampled onto the observational wavelength grid and
convolved with the appropriate instrumental resolution, which varies between
quasars. Finite signal-to-noise ratios (SNR) are also incorporated, assuming
SNR varies between 15 and 25 per pixel. We tested broader SNR ranges of 5–15,
25–35, and 35–45. The best-fit values and uncertainties remain largely
unchanged, though the reduced $\chi^2$ worsens with increasing SNR, reflecting
the reduced uncertainty per bin in the composite LyC. 

Our composite LyC profile model includes five free parameters: (i) mean free
path ($\lambda_{\rm mfp,HI}$), (ii) zero-point correction ($f_0$), (iii) quasar
UV spectral index ($\alpha_{\rm UV}$), (iv) quasar ionizing spectral index
($\alpha_{\rm ion}$), and (v) quasar lifetime ($t_{\rm Q}$). In Fig.
\ref{fig:parameter-sensitivity} to Fig. \ref{fig:parameter-sensitivity-6-0}, we illustrate the sensitivity of the composite
LyC profile to variations in these parameters. We find that changes in
$\alpha_{\rm UV}$ and $\alpha_{\rm ion}$ produce only minor variations in the
profile. Increasing $t_{\rm Q}$ slightly broadens the profile due to an
extended proximity zone. The shape of the composite LyC profile remains
similar when the SNR is varied. In contrast, variations in the mean
free path have a much stronger effect on the composite LyC profile, both in its
shape and overall transmission level. This highlights the strong sensitivity of
the composite LyC profile to $\lambda_{\rm mfp,HI}$, making it a robust
diagnostic for measuring the mean free path.  In addition to the five parameters listed above, we also treat $f_{912}$ as a free parameter during the fitting procedure. Varying $f_{912}$ does not require generating new models, as it is adjusted and marginalized over directly during the fitting.

For a redshift bin containing $N_{\rm qso}$ quasars, we generate $N_{\rm qso}$
simulated net LyC profiles and compute a corresponding composite LyC profile,
which constitutes a single mock realization. This procedure is repeated 100
times for each combination of the five free parameters in our model, and the
resulting 100 mock composites are used to estimate the covariance matrix for 
given model parameters. Rather than comparing the observed composite LyC profile
with simulations on a pixel-by-pixel basis, we bin the composite LyC profile in
a manner analogous to flux power spectrum analyses in \lya forest studies.
Binning the composite LyC profile is essential to mitigate small-scale
variations arising from foreground LyS absorption.  Since the foreground is
modeled statistically, binning mitigates these fluctuations, as well as pixel
correlations induced by noise in the reduction pipeline. Binning also
minimizes the influence of outliers and smooths small-scale structure, revealing
large-scale trends that are sensitive to the MFP of ionizing
photons. While the unbinned LyC flux preserves small-scale information, the
binned profile provides a more robust measure of large-scale trends, enabling
direct comparisons with theoretical models and the observationally derived LyC flux.
Binning furthemore facilitates robust error estimation for individual bins,
yielding realistic uncertainties for the MFP.



\InputFigCombine{{Parameter_Constraints_Best_Fit_Model}.pdf}{160.0}{Panels A1 to A4 show the marginalized likelihood, $-2\: \log \mathscr{L}$ (analogous to $\chi^2$), as a function of the mean free path for the “Fluctuating” model at redshifts $z = 5.08$, $5.31$, $5.65$, and $5.93$. Panels B1–B4 compare the best-fit (minimum in $-2 \: \log \mathscr{L}$) binned composite LyC profiles from simulations (black circles with error bars) with the observed profiles (red circles with error bars); the raw observed composites are shown in red curves for visual clarity. Panels C1–C4 display the raw composite LyC profiles from 100 mock realizations of the best-fit model (grey curves) compared with the observed spectrum (red curve). The binned profiles shown in Panels B1–B4 are used for parameter estimation, while the raw composite spectra in Panels C1–C4 illustrate the consistency between the model and the data across all redshifts.}{\label{fig:parameter-constraints}}
\InputFigCombine{{LyC_Profile_Parameter_Variation}.pdf}{160}{Panel A compares the forward-modeled composite LyC profile from our simulations with the observed profile. The simulated composite is constructed to match the properties of the observed stack, but is shown here for illustration rather than as the best-fit model. The forward modeling accounts for the quasar proximity effect, foreground Ly-series absorption, and the finite spectral resolution and SNR of the data. Panels B and C show the impact of varying the UV spectral index ($\alpha_{\rm UV}$) and the ionizing spectral index ($\alpha_{\rm ion}$) at the \ion{H}{I} ionization edge, both of which have negligible influence on the composite LyC shape. Panel D illustrates the effect of quasar lifetime ($t_{\rm q}$); younger quasars yield slightly stronger absorption, though the effect remains modest. Panel E demonstrates that the composite LyC profile shape is highly sensitive to the mean free path of the IGM. Panel F shows that finite SNR primarily affects the scatter among realizations rather than the mean profile shape, thereby influencing the uncertainty in parameter estimates. All profiles correspond to $z=5.1$.}{\label{fig:parameter-sensitivity}}
\InputFigCombine{{LyC_Profile_Parameter_Variation_z_5_3}.pdf}{160}{Same as Fig. \ref{fig:parameter-sensitivity} but at $z=5.31$}{\label{fig:parameter-sensitivity-5-3}}
\InputFigCombine{{LyC_Profile_Parameter_Variation_z_5_6}.pdf}{160}{Same as Fig. \ref{fig:parameter-sensitivity} but at $z=5.65$}{\label{fig:parameter-sensitivity-5-6}}
\InputFigCombine{{LyC_Profile_Parameter_Variation_z_6}.pdf}{160}{Same as Fig. \ref{fig:parameter-sensitivity} but at $z=5.93$}{\label{fig:parameter-sensitivity-6-0}}
\newpage
\section{MFP Evolution}
\InputFigCombine{{MFP_Evolution_All_Observations}.pdf}{175}{%
Figure is same  as the panel E of the Fig. \ref{fig:mfp-evolution} but shown for $z<2<6.9$. The mean free path measured from observations as well as that modeled in the simulations are also shown. }{\label{fig:mfp-evolution-all-observation}}
Fig. \ref{fig:mfp-evolution-all-observation} shows the evolution of mean free path from $z=2$ to $z=6.9$. The mean free path measured from observations by \citet{prochaska2009,fumagalli2013,worseck2014,lusso2018,becker2021,gaikwad2023,zhu2023,sindhu2024,davies2024,feron2024} and that measured in this work show a nice agreement. A power-law evolution of mean free path at $z<5.3$ matches the data very well. However, the decrease in mean free path at $z>5.3$ hints towards patchy reionization scenrio. In order to reproduce, the decrease in mean free path radiative transfer simulations of patchy reionization has been performed by \citet{kulkarni2019a,cain2021,garaldi2022,lewis2022}. These simulations show a general agreement with the measurements. 




\bsp	
\label{lastpage}
\end{document}